\documentclass[pre,twocolumn,showpacs,english,aps,longbibliography,superscriptaddress]{revtex4-2}
\usepackage{babel,graphicx,amsmath,amssymb,bm,xcolor}
\usepackage[hidelinks]{hyperref}

\usepackage{comment}

\colorlet{BLACK}{black}     
\newcommand{\avg}[1]{\left\langle #1\right\rangle}

\begin{document}

\title{\texorpdfstring{Anomalous diffusion and trajectory geometry of heavy impurities
in resistive drift-wave turbulence}{Anomalous diffusion and trajectory geometry of heavy impurities
in drift-wave turbulence}}

\author{Zetao Lin}
\affiliation{Aix-Marseille Universit\'e, CNRS, I2M, UMR 7373, 13331 Marseille, France}
\author{Benjamin Kadoch}
\affiliation{Aix-Marseille Universit\'e, CNRS, IUSTI, UMR 7343, 13453 Marseille, France}
\author{Sadruddin Benkadda}
\affiliation{Aix-Marseille Universit\'e, CNRS, PIIM, UMR 7345, 13397 Marseille, France}
\author{Kai Schneider}
\affiliation{Aix-Marseille Universit\'e, CNRS, I2M, UMR 7373, 13331 Marseille, France}
\date{\today}

\begin{abstract}

The mean square displacement (MSD) and the turning angle between consecutive trajectory displacements are key metrics for characterizing particle transport, yet they are typically analyzed independently. In this work, we investigate the relationship between these two descriptors for inertial tungsten impurities within plasma drift-wave turbulence. Utilizing direct numerical simulations of the resistive Hasegawa–Wakatani model across a range of impurity charge states, we test a recently proposed theoretical framework that predicts the mean cosine of the turning angle solely from the MSD. We show that the two closure assumptions of this framework are not satisfied individually: the length factor is about 0.8 instead of one at large lags, and displacement lengths and directions are positively correlated for inertial impurities. By applying an exact Fourier series expansion, we establish a formal connection between this mean cosine and the mean turning angle. This approach explains why the mean turning angle of heavy inertial impurities falls below \(\pi/2\) at large time lags—corresponding to a regime of superdiffusive transport—whereas that of passive tracers remains anchored near \(\pi/2\) during normal diffusion. These results provide an explicit link between the local geometric trajectory of highly charged impurities and their macroscopic anomalous transport scaling in magnetized plasma turbulence.

\end{abstract}

\maketitle

\section{Introduction}
\label{sec:intro}

Impurities influence both the performance and the operational stability of fusion
plasmas.  Heavy impurities such as tungsten, released from plasma-facing components,
radiate strongly and dilute the fuel when they accumulate in the core
\cite{Pitts2013,Angioni2021}. In the edge, cross-field transport is dominated by
turbulence driven by drift waves \cite{Horton1999}, and the two-dimensional
Hasegawa--Wakatani (HW) model \cite{Hasegawa1983} is a standard paradigm for this
turbulence \cite{Camargo1995,Bos2010}.  Earlier Lagrangian studies in HW turbulence
followed passive tracers \cite{Futatani2008,Bos2010}.  Tungsten ions, however, respond to
the $\bm{E}\times\bm{B}$ flow with a finite relaxation time, so that their trajectories
lag behind the flow.  In previous work, we showed that this inertia leads to preferential
concentration outside strongly vortical regions \cite{Lin2025a}, changes the
scale-dependent directional statistics of the trajectories \cite{Lin2025b}, and produces
non-diffusive transport, namely superdiffusion, at intermediate Stokes numbers \cite{Lin2026}.

Two families of Lagrangian diagnostics were used in these studies.  The mean square
displacement (MSD) and its scaling exponent quantify how fast particles diffuse and distinguish normal diffusion from sub- and superdiffusion
\cite{Taylor1922,Metzler2000,Lin2026}.  Geometrical diagnostics, on the other hand,
quantify how the direction of motion changes along a path.  The trajectory curvature has
been measured in three-dimensional \cite{Braun2006,Xu2007} and two-dimensional
\cite{Kadoch2011} turbulence.  The scale-dependent turning angle between consecutive
displacements, introduced to characterize random walks and biological motion
\cite{Burov2013}, was later used in three- and two-dimensional turbulence to describe how
directional correlations change with the observation scale \cite{Bos2015,Kadoch2017}, and
in our previous work also for heavy impurities in drift-wave turbulence \cite{Lin2025b}.

The two diagnostics 
are not independent: both are built from the same displacement
increments.  Recently, Hao \textit{et al.}\ \cite{Hao2026} proposed a model relating
MSD to the mean cosine of the turning angle, obtained from the law of cosines and two
closure assumptions.  The underlying relation between the correlation of consecutive
displacement increments and the MSD is classical, both for fractional Brownian motion
\cite{MandelbrotVanNess1968} and for correlated random walks \cite{Kareiva1983}; Hao
\textit{et al.}\ extend it to the scale-dependent mean cosine of the turning angle.

In this paper we propose an extension using an exact Fourier series to relate the mean cosine to the mean turning angle.
We then test this relation for tungsten impurities in HW turbulence, using the
MSD evaluated on the same trajectories as the turning angles, and compare the result
with the mean turning angle.
We also quantify the two closure assumptions of Ref.~\cite{Hao2026} with an exact
decomposition of the relation.
Section~\ref{sec:model} summarizes the models, Sec.~\ref{sec:theory} derives the relation,
Sec.~\ref{sec:results} compares it with the simulations, and Sec.~\ref{sec:conclusion}
concludes.

\section{Turbulence and impurity models}
\label{sec:model}

\subsection{Hasegawa--Wakatani model}

The turbulent plasma fields are obtained by integrating the two-dimensional HW equations
for the electrostatic potential $\phi$ and the density fluctuation $n$ in the tokamak
edge \cite{Hasegawa1983,Kadoch2010},
\begin{align}
  \left(\partial_t-\nu \nabla^2\right) \nabla^2 \phi &= [\nabla^2 \phi, \phi]+c(\phi-n),
  \label{eq:hw_phi}\\
  \left(\partial_t-D \nabla^2\right) n &= [n, \phi]-\kappa\, \partial_y\phi+c(\phi-n),
  \label{eq:hw_n}
\end{align}
where $D$ is the cross-field diffusion coefficient and $\nu$ the kinematic
viscosity.  The term $\kappa\equiv-\partial_x\ln n_0$ measures the equilibrium density
gradient, which is assumed to be constant.  The Poisson bracket is
$[A,B]=\partial_xA\,\partial_yB-\partial_yA\,\partial_xB$.  The electrostatic potential $\phi$ is the
stream function of the $\bm{E}\times\bm{B}$ velocity, $\bm{u}=\nabla^\perp\phi$ with
$u_x=-\partial_y\phi$ and $u_y=\partial_x\phi$, and the vorticity is
$\omega= \nabla \times \bm{u} = \nabla^2\phi$.  The lengths are normalized by the Larmor radius $\rho_s$, time by the inverse ion cyclotron frequency $\omega_{ci}^{-1}$,
$\phi$ by the electron temperature divided by the electron charge $T_e/e$ and $n$ by the equilibrium plasma density $n_0$, as in Refs.~\cite{Bos2010,Kadoch2010}.  The
adiabaticity parameter $c=T_e k_\parallel^2/(e^2n_0\eta\,\omega_{ci})$ measures the
parallel electron response, with $\eta$ being the electron resistivity and $k_\parallel$ the
effective parallel wavenumber.  We consider the quasi-adiabatic regime $c=0.7$, relevant
for the tokamak edge \cite{Bos2010}.

Equations~\eqref{eq:hw_phi}--\eqref{eq:hw_n} are solved with a fully dealiased Fourier
pseudo-spectral method \cite{Kadoch2022}; the numerical parameters are listed in
Table~\ref{tab:numerics}.  Further details of the simulations are given in
Refs.~\cite{Lin2025a,Lin2025b,Lin2026}.

\begin{table}[t]
\caption{\label{tab:numerics}Numerical parameters of the simulations.}
\begin{ruledtabular}
\begin{tabular}{ll}
Domain, grid & $[0,64]^2$, $1024^2$ \\
Time step & $\Delta t=5\times10^{-4}$ \\
Fluid scheme & pseudo-spectral, IF--AB2 \\
$D=\nu$ & $5\times10^{-3}$ \\
$\kappa$, $c$ & $1$, $0.7$ \\
Particles & $N_p=10^4$ per Stokes number \\
Particle scheme & RK2, bilinear interpolation \\
\end{tabular}
\end{ruledtabular}
\end{table}

\subsection{Impurity particle model}

Heavy impurities are subject to the Lorentz force and to a collisional drag from the
background ions; the contribution of electrons is negligible owing to their small mass.
In normalized units the equations of motion read \cite{Lin2025b,Lin2026},
\begin{align}
  \frac{d\bm{x}_p}{dt} &= \bm{v}_p, \label{eq:dxdt}\\
  \frac{d\bm{v}_p}{dt} &= \frac{\bm{u}(\bm{x}_p,t)-\bm{v}_p}{\tau_p}
     +\alpha\left[-\nabla\phi(\bm{x}_p)+\bm{v}_p\times\bm{b}\right], \label{eq:dvdt}
\end{align}
with $\alpha=Zm_i/m_p$, where $Z$ is the charge number, $m_i$ the mass of the background ions (deuterium) and $m_p$ the mass of impurity particles.  
The relaxation time derived in Ref.~\cite{Lin2025b},
\begin{equation}
  \tau_p=\frac{m_p}{\sqrt{m_i}}\,\frac{6\sqrt2\,\pi^{3/2}\epsilon_0^2}{n_iZ^2e^4}\,
         \frac{T_i^{3/2}}{\ln\Lambda},\label{eq:taup}
\end{equation}
depends, moreover on
the ion density $n_i$,
the vacuum permittivity $\epsilon_0$, the ion temperature $T_i$ and the
Coulomb logarithm $\ln\Lambda$; the reference plasma parameters are listed in
Table~\ref{tab:taup_input}.  
Equation~\eqref{eq:taup} is the limit $m_p\gg m_i$ and gives the relaxation time in SI
units; it is multiplied by the ion cyclotron frequency
$\omega_{ci}=eB/m_i$ to obtain the normalized relaxation time used in Eq.~\eqref{eq:dvdt}.

The Stokes number $St=\tau_p/\tau_\eta$ compares $\tau_p$ with
the flow time scale $\tau_\eta=0.35$ obtained from the vorticity field; Table~\ref{tab:params}
lists the resulting parameters for tungsten ions.  
Fluid tracers ($St=0$) follow
$\bm{v}_p=\bm{u}(\bm{x}_p,t)$.

\begin{table}[t]
\caption{\label{tab:taup_input}Reference parameters of the deuterium plasma used to calculate the relaxation
time.}
\begin{ruledtabular}
\begin{tabular}{cccc}
$n_i$ & $T_i$ & $\ln\Lambda$ & $B$ \\
\hline
$10^{19}\,\mathrm{m}^{-3}$ & $0.1$\,eV & $10$ & $1$\,T \\
\end{tabular}
\end{ruledtabular}
\end{table}

\begin{table}[t]
\caption{\label{tab:params}Tungsten ions $^{184}_{\ 74}\mathrm{W}^{Z+}$: charge number $Z$,
normalized relaxation time $\tau_p$, parameter $\alpha$, Stokes number $St$, and long-time
MSD exponent $\mu$ from Ref.~\cite{Lin2026}.}
\begin{ruledtabular}
\begin{tabular}{ccccc}
$Z$ & $\tau_p$ & $\alpha=Zm_i/m_p$ & $St$ & $\mu$ \\
\hline
tracer & --   & --   & 0    & 0.97 \\
60     & 0.01 & 0.66 & 0.03 & 0.97 \\
20     & 0.07 & 0.22 & 0.20 & 1.10 \\
10     & 0.29 & 0.11 & 0.83 & 1.32 \\
3      & 3.20 & 0.03 & 9.14 & 1.21 \\
\end{tabular}
\end{ruledtabular}
\end{table}

Particles are injected once the turbulence is statistically stationary and advanced in the
same HW flow, with the parameters of Table~\ref{tab:numerics}.  Positions are unwrapped across
the periodic boundaries before increments are computed.
The simulations are run over four hundred eddy turnover times~\cite{Lin2025b}. 
Details on the numerical simulation for fluid particles can be found in~\cite{Kadoch2022}.

\section{Turning angle and MSD}
\label{sec:theory}

\begin{figure}[t]
  \centering
  \includegraphics[width=0.95\columnwidth]{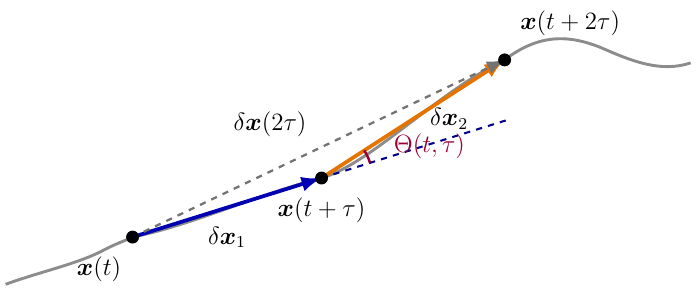}
  \caption{Three point geometry used to define the relative turning angle along a particle
  trajectory.  The two consecutive displacement vectors are
  $\delta\bm{x}_1=\bm{x}(t+\tau)-\bm{x}(t)$ and $\delta\bm{x}_2=\bm{x}(t+2\tau)-\bm{x}(t+\tau)$,
  and their relative turning angle is $\Theta(t,\tau)$.}
  \label{fig:geometry}
\end{figure}

As shown in Fig.~\ref{fig:geometry}, for a particle $p$ and a time lag $\tau$, we consider two
consecutive displacements along the same trajectory,
\begin{equation}
  \delta\bm{x}_1=\bm{x}_p(t+\tau)-\bm{x}_p(t),\qquad
  \delta\bm{x}_2=\bm{x}_p(t+2\tau)-\bm{x}_p(t+\tau).
  \label{eq:increments}
\end{equation}
The relative turning angle
$\Theta(t,\tau)\in[0,\pi]$ is defined by
\begin{equation}
  \cos\Theta(t,\tau)=\frac{\delta\bm{x}_1\cdot\delta\bm{x}_2}{|\delta\bm{x}_1|\,|\delta\bm{x}_2|}.
  \label{eq:cos_theta}
\end{equation}
The mean angle $\theta(\tau)=\avg{\Theta}$ and the mean directional cosine
$\avg{\cos\Theta(\tau)}$ are averaged over particles and 
time $t$,
and the
lagged MSD is
\begin{equation}
  M(\tau)=\avg{|\bm{x}_p(t+\tau)-\bm{x}_p(t)|^2}.
  \label{eq:lagged_msd}
\end{equation}

Figure~\ref{fig:geometry} also illustrates the connection with the MSD.  The two
consecutive displacement vectors determine the cosine of the relative turning angle, while
their vector sum gives the displacement over the doubled lag,
$\bm{x}_p(t+2\tau)-\bm{x}_p(t)=\delta\bm{x}_1+\delta\bm{x}_2$.  Applying the law of cosines,
the squared displacement over $2\tau$ can be written, sample by sample, as
\begin{equation}
  |\delta\bm{x}_1+\delta\bm{x}_2|^2=|\delta\bm{x}_1|^2+|\delta\bm{x}_2|^2+2|\delta\bm{x}_1|\,|\delta\bm{x}_2|\cos\Theta .
  \label{eq:law_cosines}
\end{equation}
For statistically stationary increments, $\avg{|\delta\bm{x}_1|^2}=\avg{|\delta\bm{x}_2|^2}=M(\tau)$ and
$\avg{|\delta\bm{x}_1+\delta\bm{x}_2|^2}=M(2\tau)$, so that
\begin{equation}
  M(2\tau)=2M(\tau)+2\avg{|\delta\bm{x}_1|\,|\delta\bm{x}_2|\cos\Theta}.
  \label{eq:msd_angle_exact}
\end{equation}
Writing $a=|\delta\bm{x}_1|$ and $b=|\delta\bm{x}_2|$, and dividing
Eq.~\eqref{eq:msd_angle_exact} by $2M(\tau)$, we obtain
\begin{equation}
  \frac{M(2\tau)}{2M(\tau)}-1=\frac{\avg{ab\cos\Theta}}{M(\tau)} .
  \label{eq:Q_ratio}
\end{equation}
Note that the mean of the product $ab\cos\Theta$ is the product of the means of $ab$ and of
$\cos\Theta$, plus their covariance,
\begin{equation}
  \avg{ab\cos\Theta}=\avg{ab}\avg{\cos\Theta}+\mathrm{Cov}(ab,\cos\Theta),
  \label{eq:cov_split}
\end{equation}
which is the definition of the covariance,
$\mathrm{Cov}(ab,\cos\Theta)=\avg{ab\cos\Theta}-\avg{ab}\avg{\cos\Theta}$.
Inserting Eq.~\eqref{eq:cov_split} into Eq.~\eqref{eq:Q_ratio} gives the exact identity
\begin{equation}
  Q(\tau)\equiv\frac{M(2\tau)}{2M(\tau)}-1=R(\tau)\,\avg{\cos\Theta(\tau)}+K(\tau),
  \label{eq:exact_identity}
\end{equation}
with the length factor $R$ and the normalized covariance $K$,
\begin{equation}
  R(\tau)=\frac{\avg{ab}}{M(\tau)},\qquad
  K(\tau)=\frac{\mathrm{Cov}(ab,\cos\Theta)}{M(\tau)} .
  \label{eq:RK}
\end{equation}
The length factor $R$ compares the mean product of the two consecutive displacement lengths
with their mean square: it equals one when the two displacements always have the same length
and decreases as their lengths differ.  The covariance $K$ measures whether the displacement
lengths and the turning angle are related: it vanishes
when they are uncorrelated.

Hao \textit{et al.}\ \cite{Hao2026} assume that the product of the two displacement lengths is
only weakly correlated with the cosine, $\avg{|\delta\bm{x}_1|\,|\delta\bm{x}_2|\cos\Theta}\simeq\avg{|\delta\bm{x}_1|\,|\delta\bm{x}_2|}\avg{\cos\Theta}$, and use the
Cauchy--Schwarz upper bound $\avg{|\delta\bm{x}_1|\,|\delta\bm{x}_2|}\le M(\tau)$ as an estimate of the length factor, that is, they set $K=0$ and $R=1$ in
Eq.~\eqref{eq:exact_identity}.  
This gives
\begin{equation}
  \avg{\cos\Theta(\tau)}\simeq Q(\tau)={}\frac{M(2\tau)}{2M(\tau)}-1 \, .
  \label{eq:hao}
\end{equation}
When the MSD follows a power law, $M(\tau)\propto\tau^\mu$, over the range from $\tau$ to
$2\tau$, Eq.~\eqref{eq:hao} reduces to
\begin{equation}
  \avg{\cos\Theta(\tau)}\simeq 2^{\mu-1}-1 .
  \label{eq:hao_mu}
\end{equation}
In the following, $\mu_2=\log_2[M(2\tau)/M(\tau)]$ denotes the exponent over this
range.
For normal diffusion, $\mu=1$ gives $\avg{\cos\Theta (\tau)}\simeq0$.  For superdiffusion, $1<\mu<2$ gives a
positive mean cosine, consistent with the directional persistence between consecutive
increments, while $0<\mu<1$ gives a negative mean cosine.

Equation~\eqref{eq:hao} concerns $\avg{\cos\Theta (\tau)}$, whereas the turning-angle statistics of
Refs.~\cite{Bos2015,Kadoch2017,Lin2025b} report the mean angle $\theta (\tau)=\avg{\Theta (\tau)}$, and in
general $\theta (\tau) \neq\arccos\avg{\cos\Theta (\tau)}$.  
The Fourier cosine series 
of $\Theta (\tau)$ on $[0,\pi]$ (see e.g., \cite{Gradshteyn2007}),
\begin{equation}
  \Theta (\tau) =\frac{\pi}{2}-\frac{4}{\pi}\sum_{n\ \mathrm{odd}}\frac{\cos n\Theta (\tau)}{n^2},
  \label{eq:fourier}
\end{equation}
gives, after averaging and omitting the argument $\tau$,
\begin{align}
  \theta &= \frac{\pi}{2}-\frac{4}{\pi}\left[\avg{\cos\Theta}+\frac{\avg{\cos3\Theta}}{9}
            +\frac{\avg{\cos5\Theta}}{25}+\cdots\right] \nonumber\\
         &\simeq \frac{\pi}{2}-\frac{4}{\pi}\avg{\cos\Theta} \nonumber\\
         &\simeq \frac{\pi}{2}-\frac{4}{\pi}\left(2^{\mu-1}-1\right) ,
  \label{eq:theta_series}
\end{align}
where the last line follows from Eq.~\eqref{eq:hao_mu}.

\section{Results}
\label{sec:results}

\begin{figure}[t]
  \centering
  \includegraphics[width=\columnwidth]{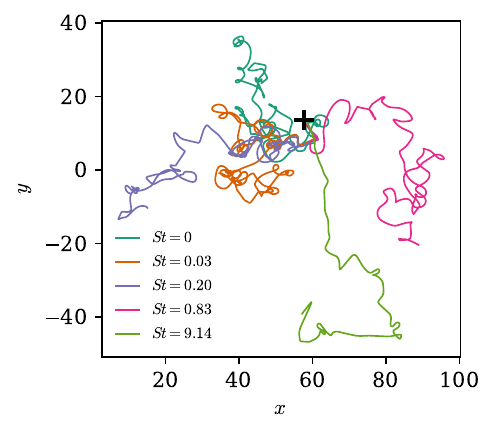}
  \caption{Trajectories of a fluid tracer and of inertial particles with different
  Stokes numbers, released from the same initial position (black cross) and followed over the
  whole time window $T=150$.  The periodic domain $[0,64]\times[0,64]$ is unwrapped to display
  continuous paths.}
  \label{fig:trajectories}
\end{figure}

Figure~\ref{fig:trajectories} shows representative particle trajectories $\bm{x}_p(t)$ for fluid
tracers and inertial tungsten particles released from the same initial position.  The periodic
domain is extended for visualization so that trajectories remain continuous when particles
cross a boundary.  Fluid tracers and particles with very small Stokes number show strongly
irregular and curly paths driven by turbulent advection.  Their relaxation time is short enough that they
instantaneously adjust to changes of the local plasma velocity, so the path keeps the strong
directional variability of the turbulent flow. 
At intermediate Stokes number, and especially
around $St=0.83$, the trajectories change character: particles are
intermittently trapped in regions of the flow and then undergo long excursions to new locations.
At high Stokes number, inertia dominates the short time response.  The particles are less
influenced by the instantaneous fluid motion and tend to maintain their momentum.

\begin{figure*}[t]
  \centering
  \includegraphics[width=0.9\textwidth]{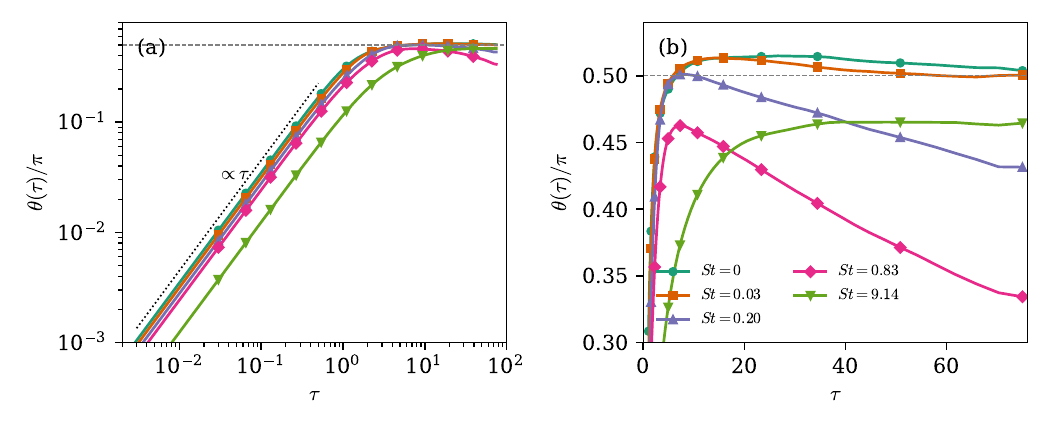}
  \caption{Mean relative turning angle $\theta(\tau)/\pi$ for different Stokes
  numbers.  (a) Full range of time lags on logarithmic axes; the dotted line indicates
  $\theta\propto\tau$.  (b) Large time lags on linear axes.  The dashed lines mark
  $\theta=\pi/2$.}
  \label{fig:mean_angle}
\end{figure*}

Figure~\ref{fig:mean_angle}(a) shows the mean relative turning angle $\theta(\tau)$ over the
full range of time increments.  At sufficiently small time lags, the direction of motion
changes at an approximately constant local rate.  The angle between consecutive
displacement vectors therefore grows approximately in proportion to $\tau$, giving the
observed linear increase of the mean relative turning angle.  At short time lags, increasing $St$ generally
reduces the mean relative turning angle.  This behavior is consistent with the finite particle
response time, which reduces the influence of rapid flow fluctuations on the direction of
particle motion.

Figure~\ref{fig:mean_angle}(b) highlights the behavior at larger time lags.  Fluid tracers and
particles with $St=0.03$ remain close to $\pi/2$, the reference mean angle for independent,
isotropically distributed displacement directions.  At the largest lags shown, the mean angles
for $St=0.20$, $0.83$, and $9.14$ lie below this reference value.  The reduced mean turning
angles of inertial particles at large lags are consistent with more persistent displacement
directions.

\begin{figure}[t]
  \centering
  \includegraphics[width=0.9\columnwidth]{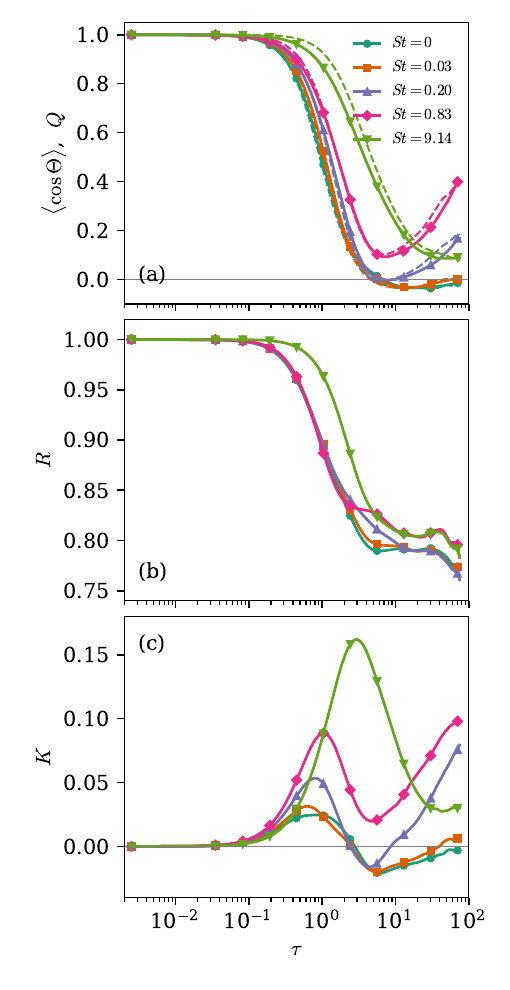}
  \caption{Test of the closure~\eqref{eq:hao}.  (a) Measured mean cosine
  $\avg{\cos\Theta(\tau)}$ (solid lines with symbols) and $Q(\tau)=M(2\tau)/2M(\tau)-1$ (dashed
  lines).  (b) Length factor $R$.  (c) Normalized covariance $K$.}
  \label{fig:closure}
\end{figure}

Equation~\eqref{eq:theta_series} explains this behavior.  At large lags the directions of
consecutive displacements are only weakly correlated, the higher harmonics are negligible, and
$\theta\simeq\pi/2-(4/\pi)\avg{\cos\Theta}$.  The deviation of the mean angle from $\pi/2$ is
then set by the sign of the mean cosine, which Eq.~\eqref{eq:hao_mu} relates to the transport
regime.  Inertial particles are superdiffusive at large lags ($\mu>1$), so that
$\avg{\cos\Theta}>0$ and $\theta<\pi/2$.  Tracers and particles with $St=0.03$ diffuse
normally ($\mu\simeq1$), so that $\avg{\cos\Theta}\simeq0$ and $\theta\simeq\pi/2$.  Table~\ref{tab:angle} makes this quantitative at
a large lag, $\tau=50$.  It lists the MSD exponent $\mu_2=\log_2[M(2\tau)/M(\tau)]$ and the measured values of the
mean cosine, $\avg{\cos\Theta}$, and of the mean angle, $\theta$, which are computed directly from the trajectories.  The
lagged MSD, Eq.~\eqref{eq:lagged_msd}, and $\avg{\cos\Theta}$ and
$\theta$ are averaged over the $10^4$ particles of each Stokes number and over all start times $t$ with $t+2\tau\le T$, where $T=150$ is the length of the trajectories.
The inertial particles have $\mu_2>1$ and positive mean cosines, whereas the tracers and
$St=0.03$ have $\mu_2\simeq1$ and $\avg{\cos\Theta}\simeq0$.  The first-harmonic estimate
$\pi/2-(4/\pi)\avg{\cos\Theta}$ reproduces the measured mean angle to within $3\times10^{-3}$;
this difference is the total contribution of the higher harmonics in Eq.~\eqref{eq:theta_series}.
Table~\ref{tab:angle} also lists the estimates of the mean cosine and of the mean angle obtained from the MSD alone.
The first, $Q=M(2\tau)/(2M(\tau))-1$, is the estimate of the
measured mean cosine $\avg{\cos\Theta}$ given by the closure, Eq.~\eqref{eq:hao}.  The second,
$\theta_Q=\pi/2-(4/\pi)Q$, is the estimate of the measured mean angle $\theta$ obtained by replacing
$\avg{\cos\Theta}$ by $Q$ in the first-harmonic estimate.  The difference between the estimate $Q$ and the measured
$\avg{\cos\Theta}$, and hence between $\theta_Q$ and the measured $\theta$, is the error of the closure,
Eq.~\eqref{eq:hao}; it is analyzed in Fig.~\ref{fig:closure}.\\

\begin{table}[th!]
\caption{\label{tab:angle}MSD exponent $\mu_2$, mean cosine and mean angle at $\tau=50$.}
\begin{ruledtabular}
\begin{tabular}{cccccc}
$St$ & $\mu_2$ & $Q$ & $\avg{\cos\Theta}$ & $\theta_Q$ & $\theta$ \\
\hline
0 & 0.97 & $-0.022$ & $-0.024$ & 1.599 & 1.602 \\
0.03 & 1.00 & $0.001$ & $-0.005$ & 1.569 & 1.577 \\
0.20 & 1.20 & $0.148$ & $0.111$ & 1.383 & 1.428 \\
0.83 & 1.42 & $0.342$ & $0.312$ & 1.136 & 1.172 \\
9.14 & 1.13 & $0.097$ & $0.085$ & 1.448 & 1.462 \\
\end{tabular}
\end{ruledtabular}
\end{table}

Figure~\ref{fig:closure}(a) tests Eq.~\eqref{eq:hao} over the full range of lags.  For
$St\le0.83$ the MSD-based estimate $Q$ follows the measured mean cosine to within $0.05$.  For
$St=9.14$, $Q$ overestimates the mean cosine at intermediate lags, by up to $0.09$.

Figures~\ref{fig:closure}(b) and~\ref{fig:closure}(c) show the two terms of the
identity~\eqref{eq:exact_identity}, which holds up to a finite-sample residual below $0.015$
for $\tau\le60$.  The length factor $R$ equals one at small lags and decreases to about $0.8$
for $\tau\gtrsim10$ at all Stokes numbers.  The covariance $K$ remains small for the tracers
and for $St=0.03$, but it takes larger, positive values for the more inertial particles, up to
$0.16$ for $St=9.14$.  A positive $K$ means that the lengths and the directions of consecutive
displacements are correlated: when the two consecutive displacements are long, the turning angle
between them is smaller than when they are short.

Neither closure assumption is therefore satisfied for the inertial particles.  The error of Eq.~\eqref{eq:hao} is
$Q-\avg{\cos\Theta}=(R-1)\avg{\cos\Theta}+K$, and its two terms have opposite signs for the inertial particles.  For $St=0.83$ at $\tau=50$, for example,
$(R-1)\avg{\cos\Theta}=-0.061$ and $K=0.091$, so that $Q-\avg{\cos\Theta}=0.030$, which is the
difference seen in Table~\ref{tab:angle}.  At this lag the covariance term is the larger of the
two for all three inertial cases, so that $Q$ overestimates the mean cosine and $\theta_Q$
underestimates the mean angle.  The conclusion drawn from Table~\ref{tab:angle} is not affected:
for the three inertial cases, which have $\mu_2>1$, both $\theta_Q$ and the measured $\theta$ lie
below $\pi/2$.


\section{Conclusions}
\label{sec:conclusion}

The relation established between the mean square displacement (MSD) and the relative turning angle of impurity trajectories, which provides a coarse-grained measure of their curvature, offers a geometrical interpretation of superdiffusion in terms of the preferential alignment of successive displacement directions. We have further shown that the mean turning angle $\theta$ can be expressed exactly through a Fourier series.

At large time lags, where the contributions from higher harmonics in the Fourier series become small, this relation shows that the positive mean cosine characteristic of inertial impurities corresponds to a mean turning angle below $\pi/2$, whereas 
tracers remain close to the isotropic value $\pi/2$.
The comparison between the MSDs of tungsten impurities in Hasegawa--Wakatani drift-wave turbulence and the corresponding relative turning angles of their trajectories confirms the validity of this geometrical relation and provides a consistent explanation of the observed mean turning angles in terms of the MSD scaling exponents. These results thus establish a direct connection between anomalous transport and the geometrical properties of particle trajectories.
An exact decomposition of the relation between the MSD and the mean cosine shows that
the two closure assumptions are not satisfied individually: the length factor $R$ decreases to
about $0.8$ at large lags, and the covariance $K$ between displacement lengths and directions is
positive for inertial impurities.  The two resulting errors have opposite signs.  They do not
change the main result: for the inertial impurities at large lags, superdiffusion
($\mu_2>1$) corresponds to a mean turning angle below $\pi/2$.
An interesting direction for future work is to extend this framework to three-dimensional trajectories, where a corresponding relation between the MSD and multiscale torsion~\cite{Kadoch2016} may be established.

\section*{Acknowledgements}

ZL, KS and SB acknowledge the financial support from  the French Federation for Magnetic Fusion Studies (FR-FCM) and the Eurofusion consortium,  funded by the  Euratom  Research and Training Programme under Grant Agreement No. 633053. ZL and KS acknowledge partial funding from the Agence Nationale de la Recherche (ANR), project CROKE, ANR-25-CE46-2339, grant ANR-20-CE46-0010-01. Centre de Calcul Intensif d’Aix-Marseille is acknowledged for providing access to its high performance computing resources.
 
 \hfill
 
\bibliography{refs}

\end{document}